\documentclass[aps,pra,showpacs,twocolumn,groupedaddress,longbibliography]{revtex4-2}
\usepackage[utf8]{inputenc}
\usepackage{amsfonts,amssymb,amsmath,bm}
\usepackage{graphicx,epsfig,color,booktabs,tikz}
\usepackage[colorlinks=true,linkcolor=blue,citecolor=blue,urlcolor=blue]{hyperref}

\definecolor{orcidlogocol}{HTML}{A6CE39}
\DeclareRobustCommand{\orcidicon}[1]{  \href{https://orcid.org/#1}{    \tikz[baseline=-0.6ex]\node[
      fill=orcidlogocol,circle,inner sep=0.25pt,minimum size=1.45ex
    ]{\scriptsize\textcolor{white}{\sffamily iD}};  }}
\begin{document}

\title{Multi-Magnon Wannier--Stark Ladders in a Broad Class of Quantum Spin
Systems}
\author{F. X. Liu\,\orcidicon{0009-0008-9468-8972}}
\author{Z. Song\,\orcidicon{0000-0002-3315-4589}}
\email{songtc@nankai.edu.cn}

\begin{abstract}
We investigate the formation of Wannier--Stark ladders (WSLs) in interacting
quantum spin systems based on the restricted spectrum-generating algebra
(RSGA). We consider a broad class of translation-invariant spin Hamiltonians
that conserve the total spin in the $z$ direction. Upon adding a spatially
linear spin potential, the translation operator generates exact energy
ladders with a common spacing determined solely by the potential gradient
and the total magnetization. Remarkably, this ladder structure is
independent of the microscopic form of the translation-invariant
Hamiltonian. The result therefore applies to a wide range of quantum spin
models, including long-range, high-spin, and mixed-spin systems. Our results
establish a direct connection between translation symmetry, conserved
magnetization, Wannier--Stark quantization, and coherent many-body dynamics
in interacting quantum systems. As a concrete application, we study the
crossover from nonintegrability to integrability in a spin-$1$ XXZ
Heisenberg chain with single-ion anisotropy.
\end{abstract}

\affiliation{School of Physics, \href{https://ror.org/01y1kjr75}{Nankai University},
Tianjin 300071, China}
\maketitle
\section{Introduction}

\label{Introduction}

In general, a linear potential breaks translational symmetry and destroys
the conventional energy-band structure of a periodic system. In such a
setting, Wannier--Stark ladders (WSLs) provide a theoretical description of
the quantization of electronic states in a crystal subjected to a constant
electric field \cite%
{Bloch1929,wannier1959elements,Wannier1960,Glueck2002,Waschke1993}. The
existence of WSLs has been experimentally demonstrated in semiconductor
superlattices and ultracold atomic systems \cite%
{Waschke1993,BenDahan1996,Wilkinson1996,Anderson1998}. The equidistant
energy spectrum associated with WSLs is closely related to Bloch
oscillations (BOs), in which a localized wave packet undergoes periodic
motion in a lattice~\cite{Gustavsson2008}. In recent years, WSLs and BOs
have attracted considerable interest in cold-atom systems and photonics,
both as a platform for interferometric measurements and as a means of
controlling and manipulating localized wave packets \cite%
{Breid2006,Breid2007,Dreisow2009,Kling2010,Ploetz2011}. WSLs have also been
simulated in artificial quantum systems, such as superconducting circuits 
\cite{Song2024}.

The situation becomes substantially more challenging in interacting
many-body systems, where particle-particle interactions can strongly modify
the energy spectrum and the associated dynamics. In particular, the
properties of bound particle pairs in optical lattices have attracted
considerable attention with the rapid development of experimental techniques
for controlling and probing strongly correlated quantum systems. Ultracold
atoms provide an ideal platform for investigating few- and many-body quantum
phenomena, since optical lattices offer highly controllable realizations of
a wide range of interacting lattice Hamiltonians. This has stimulated
extensive experimental \cite{Winkler2006,Foelling2007} and theoretical \cite%
{Mahajan2006,Petrosyan2007,Creffield2007,Kuklov2007,
Zoellner2008,Wang2008,Valiente2008,Jin2009,Valiente2009,
Valiente2010,Javanainen2010,Wang2010,Rosch2008,Zhang2024} studies of
strongly correlated few-particle systems. In particular, it has been
demonstrated that bound particle pairs in interacting lattice systems can
exhibit periodic dynamics in the presence of a linear potential \cite%
{Khomeriki2010,Longhi2011,Longhi2012,Corrielli2013,
Lin2014,ZhangXZ2016,Zhang2024}.

In our previous work, we extended the concept of WSLs to interacting bosonic
and fermionic systems and investigated the formation of WSLs in a variety of
generalized settings, including strongly correlated and non-Hermitian
systems~\cite{ZhangSong2025}. These results demonstrate that equidistant
spectral structures can persist beyond conventional single-particle band
theory under appropriate conditions. Exact results of this kind are
particularly valuable for interacting quantum systems, where the energy
spectrum and dynamical behavior are generally difficult to obtain
analytically. This naturally raises a fundamental question: can the concept
of WSLs be further extended to quantum spin systems, where the elementary
degrees of freedom are localized spins rather than particles moving in a
lattice?

In this work, we address this question by deriving an exact result for a
broad class of quantum spin systems. We show that, under general symmetry
and conservation conditions, the many-body spectrum can be decomposed into a
set of WSLs sharing a common level spacing, irrespective of the detailed
form of the interaction. This result is established within the framework of
the restricted spectrum-generating algebra (RSGA), which provides a general
algebraic mechanism for generating equally spaced towers of many-body
eigenstates~\cite{Moudgalya2020}. This result establishes a direct
connection between translation symmetry, conserved magnetization,
Wannier--Stark quantization, and coherent many-body dynamics in interacting
quantum systems. As a concrete application, we study a spin-$1$ XXZ
Heisenberg chain with single-ion anisotropy and investigate the evolution of
the WSL structure across the crossover from nonintegrability to
integrability induced by the spatially linear spin potential.

The remainder of this paper is organized as follows. In Sec. \ref%
{sec:general_WSL}, we present the general formalism for constructing exact
WSLs in quantum spin systems based on the RSGA. In Sec. \ref%
{sec:Representative Hamiltonians}, we illustrate the applicability of the
formalism by considering several representative spin Hamiltonians, including
long-range XXZ chains, mixed-spin systems, and spin-$1$ chains, and provide
numerical demonstrations of the resulting WSL structures and associated
many-magnon dynamics. In Sec. \ref{sec:Crossover}, we investigate the effect
of the spatially linear magnetic field on the spectral statistics of a spin-$%
1$ XXZ Heisenberg chain with single-ion anisotropy, revealing a crossover
from nonintegrability to integrability. Finally, Sec. \ref{Summary}
summarizes our main results and discusses their implications.

\section{General formalism for exact Wannier--Stark ladders}

\label{sec:general_WSL}

We consider a general quantum spin model described by the Hamiltonian 
\begin{equation}
H=H_0+\omega\sum_{j=-\infty}^{\infty}j s_j^z,  \label{eq:general_H}
\end{equation}
where $s_j^\alpha$ ($\alpha=x,y,z$) denotes a spin operator at site $j$, and 
$H_0$ represents a general interacting spin Hamiltonian. We show that,
provided $H_0$ satisfies certain symmetry conditions, the many-body spectrum
of $H$ can be organized into multiple sets of exact WSLs. Within each
conserved-$S^z$ sector, the corresponding ladder consists of equally spaced
energy levels, with the spacing determined by the eigenvalue of $S^z$.

The required conditions are as follows. (i) The total spin in the $z$
direction, 
\begin{equation}
S^{z}=\sum_{j=-\infty }^{\infty }s_{j}^{z},
\end{equation}%
is conserved, 
\begin{equation}
\lbrack S^{z},H_{0}]=0.  \label{eq:Sz_conserv}
\end{equation}%
(ii) $H_{0}$ is translationally invariant, 
\begin{equation}
\lbrack T_{r},H_{0}]=0,  \label{eq:tran sym}
\end{equation}%
where $T_{r}$ denotes translation by $r$ lattice sites and is defined by 
\begin{equation}
T_{r}s_{j}^{\alpha }T_{r}^{-1}=s_{j+r}^{\alpha }.  \label{eq:T_r}
\end{equation}

\noindent \textit{Proof.} We establish the existence of the exact WSLs
within the framework of the RSGA. Under the above assumptions, the
translation operator does not commute with the full Hamiltonian. In fact, 
\begin{equation}
\lbrack H,T_{r}]=r\omega S^{z}T_{r},  \label{eq:HT_commutator}
\end{equation}%
while 
\begin{equation}
\lbrack \lbrack H,T_{r}],T_{r}]=0,  \label{eq:nested_commutator}
\end{equation}%
where we have used 
\begin{equation}
\lbrack S^{z},T_{r}]=0.
\end{equation}%
Thus, $T_{r}$ satisfies the defining nested-commutator structure of an RSGA
generator.

Consider an eigenstate $|\psi _{0}\rangle $ belonging to the sector with
fixed total spin $S^{z}=m$, 
\begin{equation}
H|\psi _{0}\rangle =E_{0}|\psi _{0}\rangle ,\qquad S^{z}|\psi _{0}\rangle
=m|\psi _{0}\rangle .  \label{eq:initial_eigenstate}
\end{equation}%
Using Eq.~\eqref{eq:HT_commutator}, we obtain 
\begin{equation}
HT_{r}|\psi _{0}\rangle =\left( E_{0}+mr\omega \right) T_{r}|\psi
_{0}\rangle .
\end{equation}%
Therefore, the translated state $T_{r}|\psi _{0}\rangle $ is also an
eigenstate, with its energy shifted by $mr\omega $. Iterating this relation
gives 
\begin{equation}
|\psi _{n}\rangle =(T_{r})^{n}|\psi _{0}\rangle ,
\end{equation}%
with 
\begin{equation}
H|\psi _{n}\rangle =\left( E_{0}+nmr\omega \right) |\psi _{n}\rangle \equiv
E_{n}|\psi _{n}\rangle .  \label{eq:WSL_energy}
\end{equation}%
Hence, the resulting eigenstates form an exact WSL with the uniform level
spacing 
\begin{equation}
\Delta E=mr\omega .  \label{eq:WSL_spacing}
\end{equation}%
For an infinite system, this construction generates an unbounded ladder,
whereas for a finite system the ladder is necessarily truncated by the
finite Hilbert space and boundary conditions.

In principle, the above construction applies to any allowed value of $m$.
However, when the corresponding ladder spacing $|mr\omega |$ exceeds the
relevant energy scale of the low-energy sector under consideration, the
associated WSLs may become irrelevant to the low-energy physics.

This result has an immediate dynamical consequence. States localized in the
spatial coordinate conjugate to the translation operator undergo coherent
oscillations with a frequency determined by the linear spin potential. In a
sector containing multiple spin flips, the oscillation is naturally
interpreted as a multi-magnon BO.

\begin{figure*}[tbp]
\centering
\includegraphics[width=0.85\linewidth]{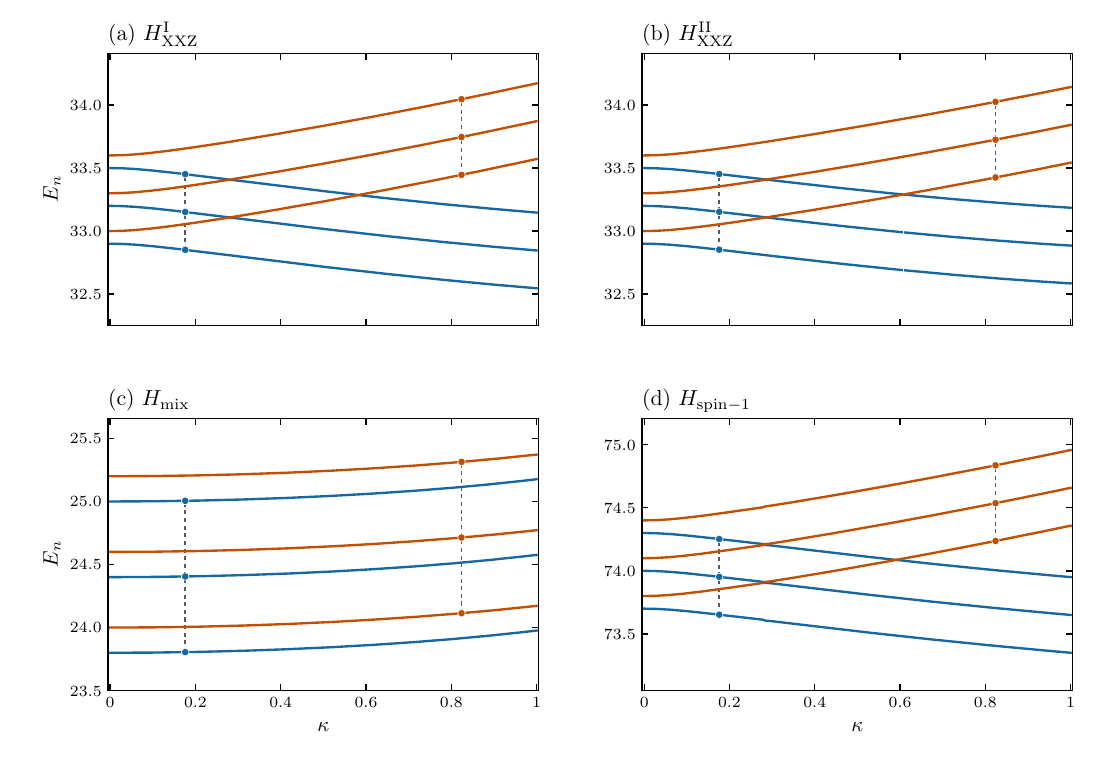}
\caption{Plots of the representative energy levels $E_{n}$ of four spin
Hamiltonians as functions of their respective model parameters. The results
are obtained by exact diagonalization for finite systems with $N=16$, three
magnons, $\protect\omega =0.1$, and $0\leq \protect\kappa \leq 1$. The four
Hamiltonians are: (a) $H_{\mathrm{XXZ}}^{\mathrm{I}}$ and (b) $H_{\mathrm{XXZ%
}}^{\mathrm{II}}$, defined in Eqs.~(\protect\ref{H_I}) and (\protect\ref%
{H_II}), respectively, with $J_{1}^{\bot }=0.25\protect\kappa $, $%
J_{2}^{\bot }=0.12\protect\kappa $, $J_{1}^{z}=3$, $J_{2}^{z}=1$, and $g=0.2$%
; (c) $H_{\mathrm{mix}}$, defined in Eq.~(\protect\ref{H_mix}), with $%
J_{xy}=0.7\protect\kappa $, and $J_{z}=3$, where the spins on odd and even
sites are $1/2$ and $1$, respectively; and (d) $H_{\mathrm{spin-1}}$,
defined in Eq.~(\protect\ref{H_D}), with $J_{xy}=0.5\protect\kappa $, $%
J_{z}=3$, and $D=2$. The results demonstrate the emergence of energy ladders
in all four Hamiltonians, in agreement with our theoretical predictions.}
\label{fig:fig1}
\end{figure*}

\section{Representative Hamiltonians within the general framework}

\label{sec:Representative Hamiltonians}

In this section, we present several representative Hamiltonians within the
general framework\ and provide numerical demonstrations of the emergence of
WSLs and the associated multi-magnon dynamics. These numerical results serve
as direct verification of the analytical predictions.

\subsection{Type-I long-range XXZ chain}

The Hamiltonian of long-range XXZ chain of type I\ is given by%
\begin{eqnarray}
&&H_{\mathrm{XXZ}}^{\text{\textrm{I}}}=\sum\limits_{r=1}^{M}J_{r}^{\bot
}\sum\limits_{j=1}^{N}\left( \sigma _{j}^{x}\sigma _{j+r}^{x}+\sigma
_{j}^{y}\sigma _{j+r}^{y}\right)  \notag \\
&&\times \prod_{l=j+1}^{j+r-1}\sigma
_{l}^{z}+\sum\limits_{r=1}^{M}J_{r}^{z}\sum\limits_{j=1}^{N}\sigma
_{j}^{z}\sigma _{j+r}^{z}+g\sum\limits_{j=1}^{N}\sigma _{j}^{z},  \label{H_I}
\end{eqnarray}%
where $\sigma _{i}^{x,y,z}$ are the Pauli matrices at site $i$.
The parameters $J_{r}^{\bot }$ and $J_{r}^{z}$ are the transverse and
longitudinal couplings, respectively, and $g$ sets the strength of the
uniform longitudinal field. The Hamiltonian satisfies 
\begin{equation}
\lbrack S^{z},H_{\mathrm{XXZ}}^{\text{\textrm{I}}}]=0
\end{equation}%
and 
\begin{equation}
\lbrack T_{1},H_{\mathrm{XXZ}}^{\text{\textrm{I}}}]=0,
\end{equation}%
with $s_{i}^{x,y,z}=\frac{1}{2}\sigma _{i}^{x,y,z}$. Consequently, the
Hamiltonian 
\begin{equation}
H=H_{\mathrm{XXZ}}^{\text{\textrm{I}}}+\omega \sum_{j}js_{j}^{z},
\end{equation}%
belongs to the general class considered here.

This conclusion can be understood by the following analysis. By performing
the Jordan-Wigner transformation 
\begin{eqnarray}
\sigma _{j}^{z} &=&1-2c_{j}^{\dagger }c_{j}\text{, }\sigma _{j}^{y}=\mathrm{i%
}\sigma _{j}^{x}\sigma _{j}^{z},  \label{JW1} \\
\sigma _{j}^{x} &=&-\prod\limits_{l<j}\left( 1-2c_{l}^{\dagger }c_{l}\right)
\left( c_{j}+c_{j}^{\dag }\right) ,  \label{JW2}
\end{eqnarray}%
we have%
\begin{eqnarray}
H &=&\sum\limits_{r=1}^{M}2J_{r}^{\bot }\sum\limits_{j=1}^{N}
\left(c_{j}^{\dagger }c_{j+r}+\mathrm{H.c.}\right)  \notag \\
&&+\sum\limits_{r=1}^{M}J_{r}^{z}\sum\limits_{j=1}^{N}\left( 2n_{j}-1\right)
\left( 2n_{j+r}-1\right)  \notag \\
&&+\sum\limits_{j=1}^{N}\left( g-2gn_{j}\right)
-\omega \sum_{j=1}^{N}jn_{j}+C_{\omega},  \label{Hch}
\end{eqnarray}%
where $c_{j}$ and $c_{j}^{\dagger }$ are spinless fermion operators,
$n_{j}=c_{j}^{\dagger }c_{j}$ is the local number operator, and
$C_{\omega}=(\omega/2)\sum_{j=1}^{N}j$ is the constant field energy of the
fully polarized state. The mapped Hamiltonian describes spinless fermions
with long-range hopping and density-density interaction. Its energy levels
form multiple WSLs
according to the theorem in Ref.~\cite{ZhangSong2025}.

\subsection{Type-II long-range XXZ chain}

The Hamiltonian of long-range XXZ chain of type II\ is given by%
\begin{eqnarray}
&&H_{\mathrm{XXZ}}^{\text{\textrm{II}}}=\sum\limits_{r=1}^{M}J_{r}^{\bot
}\sum\limits_{j=1}^{N}\left( \sigma _{j}^{x}\sigma _{j+r}^{x}+\sigma
_{j}^{y}\sigma _{j+r}^{y}\right)  \notag \\
&&+\sum\limits_{r=1}^{M}J_{r}^{z}\sum\limits_{j=1}^{N}\sigma _{j}^{z}\sigma
_{j+r}^{z}+g\sum\limits_{j=1}^{N}\sigma _{j}^{z},  \label{H_II}
\end{eqnarray}%
which is obtained by removing the string operator $\prod_{l=j+1}^{j+r-1}%
\sigma _{l}^{z}$\ from the Hamiltonian $H_{\mathrm{XXZ}}^{\text{\textrm{I}}}$%
, in Eq. (\ref{H_I}).\ It satisfies 
\begin{equation}
\lbrack S^{z},H_{\mathrm{XXZ}}^{\text{\textrm{II}}}]=0
\end{equation}%
and 
\begin{equation}
\lbrack T_{1},H_{\mathrm{XXZ}}^{\text{\textrm{II}}}]=0.
\end{equation}%
Consequently, the Hamiltonian 
\begin{equation}
H=H_{\mathrm{XXZ}}^{\text{\textrm{II}}}+\omega \sum_{j}js_{j}^{z},
\end{equation}%
belongs to the general class considered here.

This conclusion can be understood by the following analysis. A spin-$1/2$
system can be mapped onto a system of hardcore bosons through the standard
Matsubara--Matsuda transformation. Taking the fully polarized state 
\begin{equation}
|\mathrm{vac}\rangle =|\uparrow \uparrow \cdots \uparrow \rangle
\end{equation}%
as the vacuum state, a magnon excitation at site $j$ is created by flipping
the spin from $|\uparrow \rangle $ to $|\downarrow \rangle $. We therefore
identify 
\begin{equation}
\sigma _{j}^{-}=a_{j}^{\dagger },\qquad \sigma _{j}^{+}=a_{j},\qquad \sigma
_{j}^{z}=1-2n_{j},
\end{equation}%
where $a_{j}^{\dagger }$ and $a_{j}$ are the creation and annihilation
operators of a hardcore boson, respectively, and $n_{j}=a_{j}^{\dagger
}a_{j} $ is the corresponding local number operator. On the same site, the
hardcore boson operators satisfy 
\begin{equation}
\{a_{j},a_{j}^{\dagger }\}=1,
\end{equation}%
while operators on different sites commute, 
\begin{equation}
\lbrack a_{i},a_{j}]=[a_{i},a_{j}^{\dagger }]=0,\qquad i\neq j.
\end{equation}%
Thus, hardcore bosons obey bosonic exchange statistics between different
sites. Then the Hamiltonian can be mapped to%
\begin{eqnarray}
H &=&\sum\limits_{r=1}^{M}2J_{r}^{\bot }\sum\limits_{j=1}^{N}
\left(a_{j}^{\dagger }a_{j+r}+\mathrm{H.c.}\right)  \notag \\
&&+\sum\limits_{r=1}^{M}J_{r}^{z}\sum\limits_{j=1}^{N}\left( 2n_{j}-1\right)
\left( 2n_{j+r}-1\right)  \notag \\
&&+\sum\limits_{j=1}^{N}\left( g-2gn_{j}\right)
-\omega \sum_{j=1}^{N}jn_{j}+C_{\omega},
\end{eqnarray}%
which has the same form as Eq.~\eqref{Hch} with the fermion operators
$c_{j}$ and $c_{j}^{\dagger }$ replaced by $a_{j}$ and $a_{j}^{\dagger }$,
respectively. Its energy levels form multiple WSLs according to the theorem
in Ref.~\cite{ZhangSong2025}.

\subsection{Mixed-Spin Systems}

The symmetry argument does not require all sites to carry the same spin
quantum number. It is applicable for a periodic mixed-spin chain with $%
s_{j+r}=s_{j}$, where different sites within a unit cell can have different
spin lengths. For example, we consider an alternating mixed-spin XXZ chain
described by 
\begin{equation}
H_{\mathrm{mix}}=J\sum_{j}(s_{j}^{x}s_{j+1}^{x}+s_{j}^{y}s_{j+1}^{y}+\Delta
s_{j}^{z}s_{j+1}^{z}),  \label{H_mix}
\end{equation}%
where 
\begin{equation}
s_{j}=\left\{ 
\begin{array}{cc}
\frac{1}{2}, & \text{odd }j \\ 
1, & \text{even }j%
\end{array}%
\right. .
\end{equation}

Mixed-spin quantum chains provide a natural platform for studying quantum
magnetism in systems with inequivalent local magnetic moments. In
particular, alternating spin-$1/2$ and spin-$1$ chains can be realized in
molecular magnetic materials such as the 1,3-propylenebis(oxamato) (pba)
complex $\mathrm{NiCu(pba)(D_{2}O)_{3}\cdot 2D_{2}O}$, where the $\mathrm{Cu}%
^{2+}$ and $\mathrm{Ni}^{2+}$ ions carry effective spin-$1/2$ and spin-$1$
degrees of freedom, respectively \cite{Hagiwara1998}. The magnetic
properties of this compound have been experimentally investigated through
magnetic susceptibility and magnetization measurements and were found to be
consistent with a ferrimagnetic spin-$1/2$--$1$ Heisenberg chain \cite%
{Hagiwara1998}. Such mixed-spin XXZ chains have been extensively studied as
anisotropic quantum ferrimagnets, exhibiting characteristic magnetization
plateaus and distinct low-energy magnetic excitations \cite%
{Chen2002,Brehmer1997}. This experimentally motivated mixed-spin platform
also provides a natural setting for exploring nonequilibrium phenomena,
including magnon propagation, multi-magnon dynamics, and BOs in quantum
ferrimagnetic chains.

Indeed, the Hamiltonian is invariant under translation by one unit cell, $%
[T_{2},H_{\mathrm{mix}}]=0$, due to the relation $s_{j+2}=s_{j}$.
Consequently, the Hamiltonian%
\begin{equation}
H=H_{\mathrm{mix}}+\omega \sum_{j}js_{j}^{z}
\end{equation}%
produces the same exact WSL structure. This observation considerably
enlarges the scope of the mechanism: the local Hilbert-space dimension and
the spin magnitude can vary within a unit cell without affecting the
underlying algebra.

\subsection{Numerical demonstrations}

In this subsection, we provide numerical demonstrations of the emergence of
WSLs and the associated many-body dynamics for several representative spin
models. These numerical results serve as direct verification of the
analytical predictions.

We use exact diagonalization in the three-magnon sector of open chains
with $N=16$. At each $\kappa$, we identify two central rungs by matching
eigenstates to local modes formed from compact three-magnon configurations
near the chain center. We select the neighboring rungs by maximizing the
overlaps with each central eigenstate translated by one unit cell to the
left and right. We retain triplets with translation overlaps of at least
$0.90$ and a weight of at least $0.65$ on compact configurations for each
state. The selected levels in each triplet are approximately equally
spaced at fixed $\kappa$, as shown in Fig.~\ref{fig:fig1}.

The existence of such ladder structures can also be identified from the
dynamical evolution of quantum states. To demonstrate this feature, we
simulate the time evolution governed by the corresponding Hamiltonians. The
initial state is chosen as 
\begin{equation}
|\Psi (0)\rangle =\frac{1}{\sqrt{\Omega }}\sum_{n}e^{-\alpha
^{2}(n-n_{c})^{2}}|\psi _{n}\rangle ,
\end{equation}%
where $\Omega $ is the normalization factor and $|\psi _{n_{c}}\rangle $ is
selected as the eigenstate with energy $E_{n_{c}}$ closest to the middle of
the ladder. The parameter $\alpha $ controls the width of the Gaussian
distribution and, consequently, the spatial profile of the initial state. To
characterize the spatial distribution of the evolved state, we calculate the
local magnetization,

\begin{equation}
M_{j}(t)=\langle \Psi (t)|s_{j}^{z}|\Psi (t)\rangle ,  \label{Mj(t)}
\end{equation}%
where the evolved state is given by $|\Psi (t)\rangle =e^{-iHt}|\Psi
(0)\rangle $.

\begin{figure*}[tbh]
\centering
\includegraphics[width=1.0\textwidth]{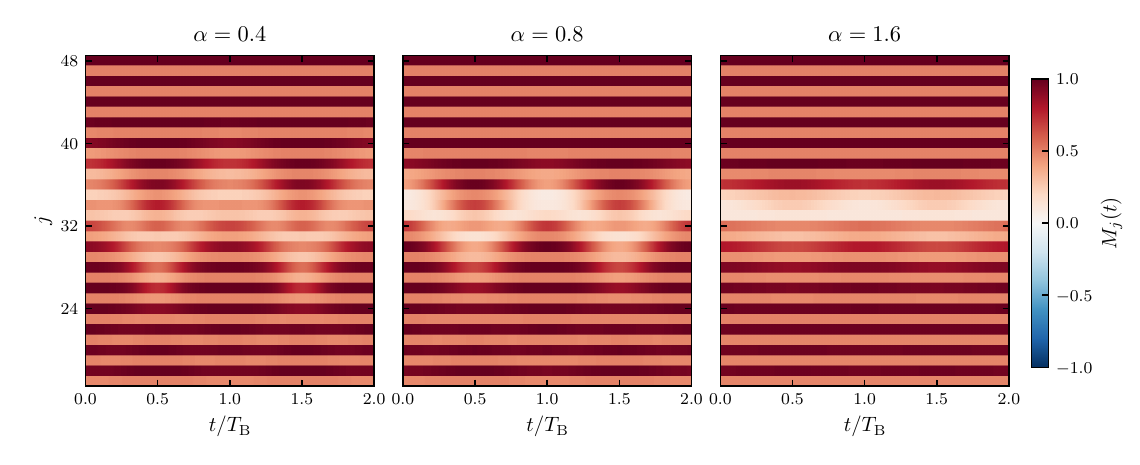}
\caption{Plots of the local magnetization defined in Eq. (\protect\ref{Mj(t)}%
) for the Hamiltonian $H_{\mathrm{mix}}$ in Eq. (\protect\ref{H_mix}), with
parameters $N=64$, $J=1$, $\Delta =3$, $\protect\omega =0.008$, and three
magnons ($S^{z}=45$). The Bloch period is $T_{B}=2\protect\pi /(6\protect%
\omega )$. The initial state is prepared as $|\Psi (0)\rangle $ $=\frac{1}{%
\protect\sqrt{\Omega }}\sum_{n=-6}^{6}e^{-\protect\alpha ^{2}n^{2}}|\protect%
\psi _{n}\rangle $, within a single Wannier--Stark ladder, with $n_{c}=0$.
The parameter $\protect\alpha $ takes the values $0.4$, $0.8$, and $1.6$
from left to right. These results demonstrate that (i) the eigenstates $|%
\protect\psi _{n}\rangle $ describe local deformations of the uniform
staggered magnetization pattern, and (ii) the three-magnon wave packet
exhibits Bloch oscillations with the expected period $T_{B}$.}
\label{fig:fig2}
\end{figure*}

The results for the system corresponding to $H_{\mathrm{mix}}$ are shown in
Fig.~\ref{fig:fig2}. In all cases, persistent oscillations are observed, in
agreement with the equally spaced energy structure of the WSLs. These
coherent oscillations provide a dynamical signature of the WSL structure in
the alternating mixed-spin XXZ chain.

\section{Crossover from nonintegrability to integrability}

\label{sec:Crossover}

A generic interacting many-body Hamiltonian usually exhibits a complex
energy spectrum with nonuniform level spacings. As a result, an initially
localized state generally undergoes rapid dephasing due to the accumulation
of incommensurate phases. This behavior is expected for both integrable and
nonintegrable systems. In contrast, an exact ladder structure in the energy
spectrum provides equally spaced levels and can support coherent periodic
dynamics, which is closely related to the emergence of quantum nonthermal
states.

In this section, we investigate how an external linear field affects the
spectral statistics and the crossover between nonintegrable and integrable
regimes through a concrete interacting model.

\subsection{Spin-$1$ XXZ Heisenberg Chain with Single-Ion Anisotropy}

As a nontrivial example, we consider a spin-$1$ XXZ Heisenberg chain with
single-ion anisotropy. The Hamiltonian is given by 
\begin{equation}
\begin{aligned} H_{\text{\textrm{spin-1}}} &=J\sum_{j}\left(
s_{j}^{x}s_{j+1}^{x} +s_{j}^{y}s_{j+1}^{y} +\Delta
s_{j}^{z}s_{j+1}^{z}\right)\\ &\quad+D\sum_{j}(s_{j}^{z})^{2}, \end{aligned}
\label{H_D}
\end{equation}%
where $s_{j}^{\alpha }$ ($\alpha =x,y,z$) are spin-$1$ operators, $J$ is the
nearest-neighbor exchange coupling, $\Delta $ denotes the exchange
anisotropy, and $D$ is the single-ion anisotropy. Although the single-ion
anisotropy modifies the local energy levels and can substantially affect the
many-body properties of the chain, it preserves both the $U(1)$
spin-rotation symmetry about the $z$ axis and translational invariance.
Importantly, the model exhibits Gaussian orthogonal ensemble (GOE) level
statistics after resolving the relevant symmetry sectors~\cite{Yang2025}.
Therefore, upon introducing a spatially linear magnetic field, the
Hamiltonian 
\begin{equation}
H=H_{\text{\textrm{spin-1}}}+\omega \sum_{j}js_{j}^{z},
\end{equation}%
supports the same exact WSL structure as discussed above. Meanwhile, the
field-induced energy-level structure can substantially modify the level
statistics, potentially driving the system from a nonintegrable regime
toward an integrable one.

\subsection{Level spacing statistics}

\begin{figure*}[tbp]
\centering
\includegraphics[width=0.92\linewidth]{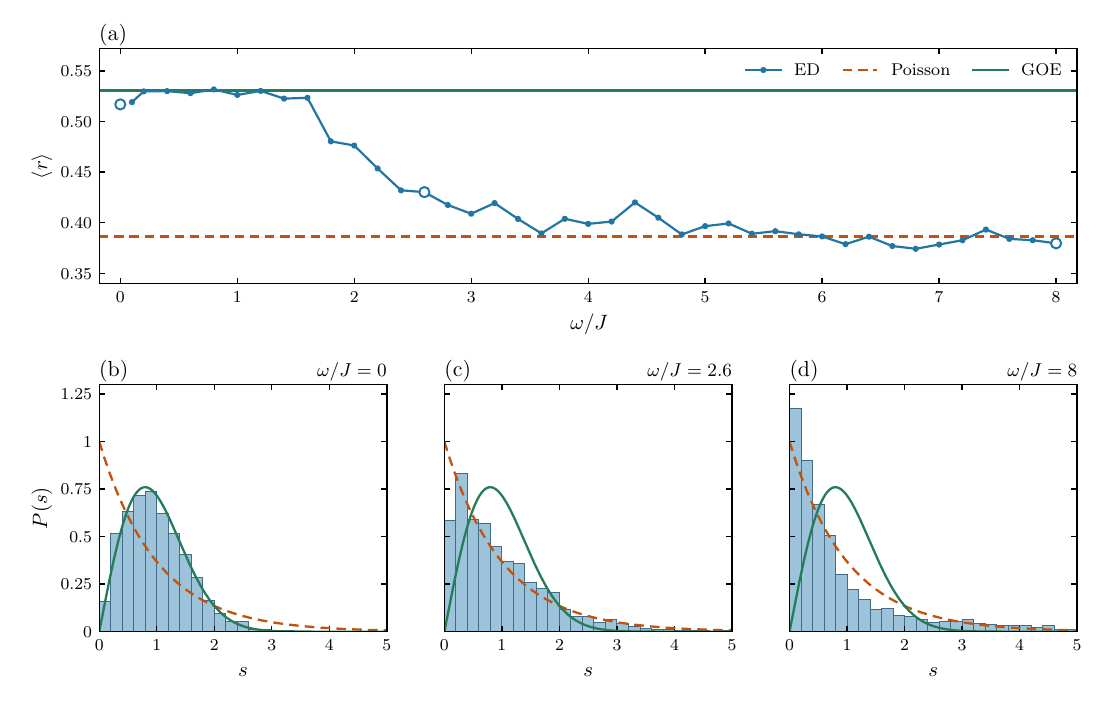}
\caption{Numerical results for the spin-1 XXZ Heisenberg chain described by
the Hamiltonian $H_{\mathrm{spin-1}}$ in Eq.~(\protect\ref{H_D}), with
parameters $N=10$, $S^{z}=0$, $J_{xy}=1$, $J_{z}=0.5$, and $D=1.2$. (a) The $%
r$ value as a function of $\protect\omega $, with $0\leq \protect\omega %
/J\leq 8$. (b)--(d) Level-spacing distributions $P(s)$ for three
representative values of $\protect\omega /J$: $0$, $2.6$, and $8$,
respectively, corresponding to the open-circle markers in panel (a). Further
discussion is provided in the main text.}
\label{fig3}
\end{figure*}

A useful way to characterize the crossover between integrable and
nonintegrable regimes is through the statistical properties of the many-body
energy spectrum. In generic nonintegrable systems, correlations between
neighboring energy levels are described by random-matrix theory and exhibit
Wigner--Dyson statistics, reflecting level repulsion. In contrast,
integrable systems typically display Poissonian level statistics, for which
neighboring levels are uncorrelated~\cite{Oganesyan2007,Atas2013}. Thus, the
level statistics provide a convenient spectral diagnostic for identifying
the degree of integrability of an interacting quantum system.

In practice, the level-spacing ratio offers a simple way to characterize
these statistical properties without requiring spectral unfolding~\cite%
{Oganesyan2007,Atas2013}. For an ordered set of energy levels ${E_{l}}$, we
define the consecutive level spacings as 
\begin{equation}
s_{l}=E_{l}-E_{l-1},
\end{equation}%
and the corresponding spacing ratio as 
\begin{equation}
r_{l}=\frac{\min (s_{l},s_{l+1})}{\max (s_{l},s_{l+1})}.
\end{equation}%
The mean value $\langle r\rangle $ approaches $\langle r\rangle \simeq 0.53$
and $\langle r\rangle \simeq 0.60$ for Wigner--Dyson statistics associated
with the GOE and Gaussian unitary ensemble, respectively, whereas $\langle
r\rangle \simeq 0.39$ for Poisson statistics. The level-spacing ratio has
been widely employed to diagnose integrability and the crossover between
integrable and nonintegrable regimes in interacting quantum systems~\cite%
{Laumann2014,Schecter2019,Zhang2023,Dong2023}.

As a benchmark, the one-dimensional spin-$1/2$ XXZ Heisenberg chain serves
as a paradigmatic integrable model, which can be solved exactly by the Bethe
ansatz \cite{Mikeska2004}. Its spectral statistics therefore provide a
natural reference for characterizing the transition toward integrability. In
contrast, the level spacing statistics of the spin-$1$ XXZ Heisenberg chain
exhibit the behavior of the GOE, indicating that the model is nonintegrable.

In the following, we use the average level-spacing ratio $\langle r\rangle $
to characterize the evolution of the spectral statistics and to identify the
crossover from nonintegrability to integrability. On the other hand, we also
computed the statistical distribution of the spacings $s$ between energy
levels, denoted as $P(s)$. We start with the case $\omega =0$. The
distribution $P(s)$\ in each sector indexed by the spin component in $z$\
direction is anticipated to follow a GOE distribution. In Fig. \ref{fig3},
we illustrate the level spacing statistics of the model with $\omega $\ and
a finite $N$. We\ find that the level spacing distribution depends on the
parameter $\omega $: (i) $\omega =0$, $P(s)$\ follows the GOE distribution
as expected; (ii) as $\omega \ $increases, the $r\ $value varies from $0.53$
to $0.39$, and\ $P(s)$ approaches to the Poisson distribution. This
demonstrates that the external field can serve as a tuning parameter for
driving the system from nonintegrability to integrability.

\section{Summary}

\label{Summary}

In summary, we have developed a general theoretical framework for
identifying exact WSLs in a broad class of quantum spin Hamiltonians. The
key requirement is that the Hamiltonian can be decomposed into two parts: an
otherwise arbitrary translationally invariant Hamiltonian and a spatially
tilted magnetic field. This framework establishes a general mechanism for
the emergence of equally spaced energy levels and provides a useful approach
to investigating many-magnon dynamics in interacting quantum spin systems.
To demonstrate the applicability of our theory, we have investigated several
representative quantum spin models and verified the predicted WSL structures
using both analytical and numerical methods. Furthermore, we have explored
the implications of the theorem for quantum integrability by examining the
energy-level statistics of these systems under different external fields.
Our numerical results reveal how the field-induced energy-level structures
are reflected in the spectral statistics and provide further insight into
the relationship between WSL formation and quantum integrability. Our
findings establish a general framework for understanding and identifying
WSLs in quantum spin systems. They also open up possibilities for exploring
field-controlled quantum dynamics and engineering unconventional
energy-level structures in quantum many-body systems.

\acknowledgments This work was supported by National Natural Science
Foundation of China (under Grant No. 12374461).

\bibliographystyle{plain}
\bibliography{reference}

\end{document}